\documentclass[aps,prl,reprint,amsmath,amssymb,longbibliography,floatfix]{revtex4-2}
\usepackage{graphicx}
\usepackage{hyperref}
\newcommand{\av}[1]{\left\langle #1 \right\rangle}
\newcommand{\tc}{t_{C_4}}
\newcommand{\td}{t_D}
\begin{document}
\title{Wall motion and localized dissipation during polarization reversal}
\author{Satori Tsuzuki}
\date{December 5, 2026}
\begin{abstract}
A growing domain pattern can reach its greatest perimeter while irreversible loss is still rising. In a driven scalar film, the fourth spectral moment of polarization and total wall length peak before global dissipation in 24 seed layouts at three fields. In two layouts, the structural maximum occurs at nearly fixed reversal progress for each layout, while two loss peaks exchange rank. In a third, two structural peaks exchange rank while maximum dissipation stays near 82\% reversal. A small difference in wall length competes with the fourth moment per unit length, making the structural maximum sensitive to image resolution. Regular walls outside reconnection and closure neighborhoods move faster at maximum loss than at maximum length. These neighborhoods contain 23--27\% of peak loss in median comparisons. The timing of a structural marker thus depends on both the evolving wall pattern and which subsequent burst produces the greatest loss.
\end{abstract}
\maketitle
\raggedbottom

The total length of a growing domain boundary can reach its maximum while rapid local switching is still under way. A real-space image of polarization contains the geometry of these boundaries, whereas irreversible energy loss depends on their motion. Relating the two would make a static spatial measurement informative about a subsequent kinetic event. Classical theories of domain growth and impingement describe the evolution of switched volume~\cite{Ishibashi1971}. Phase-field calculations resolve individual switching pathways~\cite{Wang2004}, and time-resolved x-ray measurements track wall propagation during reversal~\cite{Grigoriev2006}. In phase-ordering kinetics, interface motion and energy-dissipation scaling have long been related~\cite{Allen1979,Rutenberg1995}. Here we ask which maximum comes first at fixed bias and whether changing the bias selects a different event as the largest.

In decaying Taylor--Green turbulence, the dominant wave number of a fourth-moment spectrum shifts to higher values before the viscous dissipation maximum~\cite{Tsuzuki2026}. For a film with out-of-plane polarization, the double curl provides a corresponding fourth spectral weight. The analogy leaves open whether the peak wave number moves or whether spectral power accumulates at nearly fixed scales as new wall length develops. These alternatives can be distinguished in a single scalar field.

\textit{Model and observables.}---Consider an isothermal, ideally screened film with $\mathbf P=p(x,y,t)\hat{\mathbf z}$ uniform through its thickness. In dimensionless units the free energy per unit area and its gradient flow are
\begin{align}
 g &= \av{\tfrac14(p^2-1)^2+\tfrac12|\nabla p|^2-ep},\\
 u\equiv\partial_t p &= \nabla^2p+p-p^3+e,\qquad
 D=\av{u^2}=-\dot g.\label{eq:flow}
\end{align}
Here $e$ is a constant field, angular brackets denote an area average, and gradients are in the film plane. Periodicity removes boundary work. Mobility has been absorbed into the time unit. $D$ measures polarization relaxation. A switching-current proxy $J=\av{u}$ probes only the first moment of the rate, with $D=J^2+\mathrm{Var}(u)$.

For this polarization geometry $\nabla\times\nabla\times\mathbf P=-\hat{\mathbf z}\nabla^2p$. For Fourier coefficients normalized by area, set
\begin{align}
 S_4(k,t)&=\sum_{\mathbf q\,\in\,\mathrm{shell}(k)}|\mathbf q|^4
 |\hat p(\mathbf q,t)|^2,\\
 C_4(t)&=\sum_k S_4(k,t)=\av{(\nabla^2p)^2}.
 \label{eq:c4}
\end{align}
We record both $C_4$ and the wave number of the largest shell. $C_4$ weights variation across a flat diffuse wall as well as variation along a curved wall. Thus its interpretation requires the wall profile as well as the wall shape.

\textit{Geometry and motion.}---Let $p\simeq P_0(s)$ near a well-separated wall, with $s$ the signed normal distance, $v_n$ the normal speed, and $\kappa$ the signed curvature. Then $u\simeq-v_nP_0'$ and $\nabla^2p\simeq P_0''+\kappa P_0'$. If the common wall width is small relative to the local radius of curvature and interwall separation, the leading contributions are
\begin{align}
 C_4 &\simeq I_2\,L_w/A, &
 D &\simeq I_1\, (L_w/A)\,\overline{v_n^2},
 \label{eq:wall}
\end{align}
where $I_j=\int[\mathrm{d}^jP_0/\mathrm{d}s^j]^2\,\mathrm ds$, $A$ is the film-plane area, $L_w$ is the total contour length and the overbar is a length-weighted wall average. For a fixed polarization jump and a rescaled profile of width $w$, $I_2$ varies as $w^{-3}$, whereas $I_1$ varies as $w^{-1}$. At fixed width the leading dependence of $C_4$ is therefore on length. A rigidly translated isolated wall changes only the phase of its Fourier coefficients. Its contribution to $D$ scales as the square of its speed. For many walls, an increasing mean-square speed at the length maximum gives a locally increasing $D$ in Eq.~(\ref{eq:wall}). Impingement complicates this reasoning precisely when the distances between walls become comparable to their width.

An exact identity provides a separate check at impingement. Differentiating Eq.~(\ref{eq:flow}) at fixed $e$ gives $\partial_tu=\nabla^2u+(1-3p^2)u$. Hence
\begin{equation}
 \tfrac12\dot D=\av{(1-3p^2)u^2}-\av{|\nabla u|^2}.
 \label{eq:rate}
\end{equation}
The first term can amplify motion in regions with $|p|<1/\sqrt{3}$. The second reduces spatial variations of the local rate. Their difference tests whether dissipation is still rising at the observed $C_4$ maximum, without estimating a speed on an intersecting contour.

\begin{figure}[tbp]
\includegraphics[width=\columnwidth]{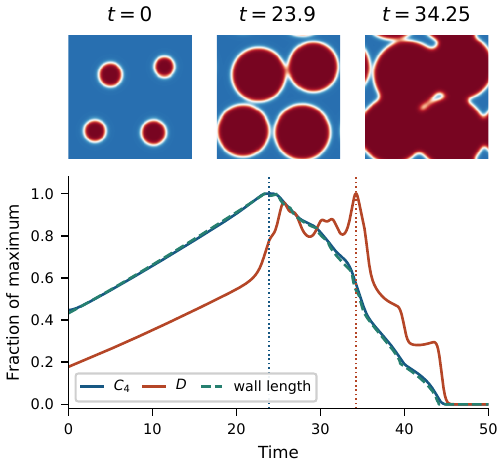}
\caption{Reversal of four domains in the reference layout at $e=0.22$. Red and blue indicate the two polarization orientations. Images show the initial state, the maximum of $C_4$, and the maximum of $D$. Each trace is normalized by its own maximum. Dotted lines mark the two peak times.}
\label{fig:reference}
\end{figure}

\textit{Timing the reversal.}---We first resolve one fixed layout with four growing domains. As neighboring domains first meet, $C_4$ reaches its maximum at $\tc=23.90$ (Fig.~\ref{fig:reference}). Dissipation reaches a local maximum at $25.65$, already about $96\%$ of its eventual maximum. The latter occurs at $\td=34.25$. The two possible lead times are therefore $1.75$ and $10.35$. The shell of greatest power visits several neighboring wave numbers in this trajectory. The timing quoted here comes from the integrated moment. The contour-length maximum at $23.35$ suggests a geometric origin for that moment.

\begin{figure}[tbp]
\includegraphics[width=\columnwidth]{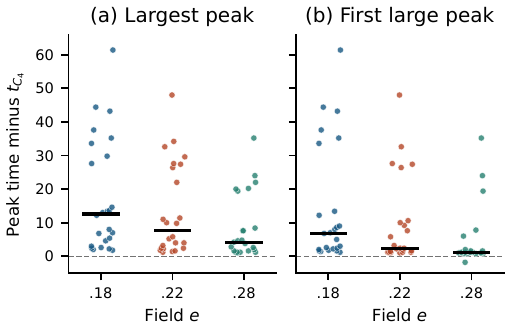}
\caption{Lead times from the fourth-moment maximum to (a) the global dissipation maximum and (b) the earliest substantial local maximum. Each point is one layout. The same 24 layouts appear at each field. Black bars show medians and horizontal jitter separates symbols. Times are dimensionless.}
\label{fig:ensemble}
\end{figure}

We independently draw 24 layouts and reuse each across the three fields. At each field, all 24 exhibit $\td>\tc$ (Fig.~\ref{fig:ensemble}). Median global leads are $12.6$, $7.8$, and $4.0$ for $e=0.18$, $0.22$, and $0.28$. Individual values span $1.8$--$61.4$, $1.2$--$48.0$, and $1.0$--$35.2$, respectively. Direct evaluation of Eq.~(\ref{eq:rate}) gives $\dot D>0$ at the sampled $\tc$ in every run. Centered time differences agree in sign.

An early burst is a distinct physical target. For a reproducible retrospective comparison we identify the first interior local maximum of $D$ at or above $90\%$ of its global maximum with prominence at least $1\%$ of that maximum. Median leads to this event are $6.9$, $2.4$, and $1.2$. At the largest field one layout has a lead of $-1.8$, with the first large burst occurring before the $C_4$ peak. Refinement gives $-1.9$. Even a positive instantaneous $\dot D$ at $\tc$ is compatible with a substantial earlier burst.

\textit{Dissipation near changes in wall topology.}---We locate the points at which the midpoint contour reconnects or disappears. At such an event $p$ takes the contour value and both in-plane derivatives of $p$ vanish. A spatial saddle marks a reconnection, including contact between expanding domains. A spatial minimum crossing the contour level marks the extinction of a pocket of negative polarization. The union of disks of radius $3w$ around events within two time units of a given frame defines the event region. The construction uses polarization geometry, independently of the dissipation intensity. It follows local changes of topology and can miss extended regions where nearby walls interact before or after reconnection.

\begin{figure*}[t]
\includegraphics[width=0.94\textwidth]{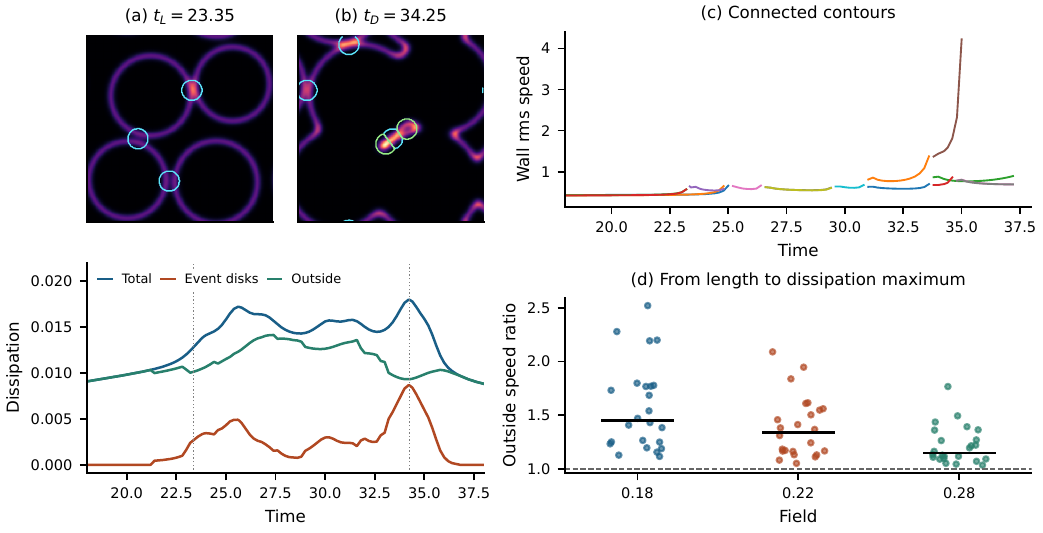}
\caption{Wall motion and the spatial distribution of loss. (a,b) Local $u^2$ at $t_L=23.35$ and $t_D=34.25$ in the reference layout. Color represents the square root of local loss on a common scale from zero (black) to the larger of the two spatial maxima (pale yellow). Cyan outlines mark saddle neighborhoods and green outlines mark pocket closures. The traces below give their combined contribution and that of the complement. (c) Rms normal speed on regular segments of each connected contour for the same reversal. Curves end or restart when contour correspondence ceases to be one-to-one. (d) Ratio of rms speeds outside event disks at $t_D$ and $t_L$ for 24 paired layouts at each field. Black bars are medians.}
\label{fig:mechanism}
\end{figure*}

Let $t_L$ be the maximum of $L_w$. Between $t_L$ and $t_D$, the median remaining length $L_w(t_D)/L_w(t_L)$ is 0.82, 0.83, and 0.90 in order of increasing field. Nevertheless $D$ increases by median factors of 1.45, 1.25, and 1.17. To measure speed independently of a fit to $D$, we interpolate $u$ and $\nabla p$ to each contour segment. The normal velocity, positive for advance into the low-polarization state, is $v_n=u/|\nabla p|$. We exclude near-singular segments with gradient below one quarter of the central slope of the corresponding planar wall. On regular segments outside the event disks, the length-weighted rms speed increases between these two times in all 72 conditions. The median ratios are 1.45, 1.34, and 1.15 [Fig.~\ref{fig:mechanism}(d)]. These are comparisons of the surviving contour ensemble at two instants. Individual contours can split, merge, or terminate in the interval.

Direct spatial integration shows why regular-wall speed alone is insufficient. At $t_D$ the median fraction of the sample occupied by the event disks is 0.9\%, 1.8\%, and 1.9\%, while the corresponding median fractions of $D$ in these disks are 26.7\%, 24.3\%, and 22.8\%. The separate pocket-closure contribution has a zero median at each field, although it can be appreciable in individual cases. For the reference reversal the combined fraction grows from 20.7\% at $t_L$ to 48.1\% at $t_D$. The outside contribution actually falls from 0.0101 to 0.0093 as wall length is lost [Fig.~\ref{fig:mechanism}(a,b)]. Faster motion on surviving walls can therefore coexist with decreasing integrated loss outside the disks. Across the three fields, the thin-wall estimate restricted to outside regular segments, $I_1\int_{\rm reg,out}v_n^2\,\mathrm dl/A$, exceeds the directly integrated outside loss at $t_D$ by median factors of 1.35, 1.19, and 1.16. The approximation captures a speed dependence but lacks quantitative closure near interacting walls. At $e=0.22$, the median ratio of the change in disk loss to the change in total loss between $t_L$ and $t_D$ is 0.49. Across the 72 conditions this signed ratio exceeds unity in four cases and is negative in three. The geometric partition is exact for each chosen mask. Its numerical attribution varies with the disk size (Appendix).

\begin{figure*}[t]
\includegraphics[width=0.94\textwidth]{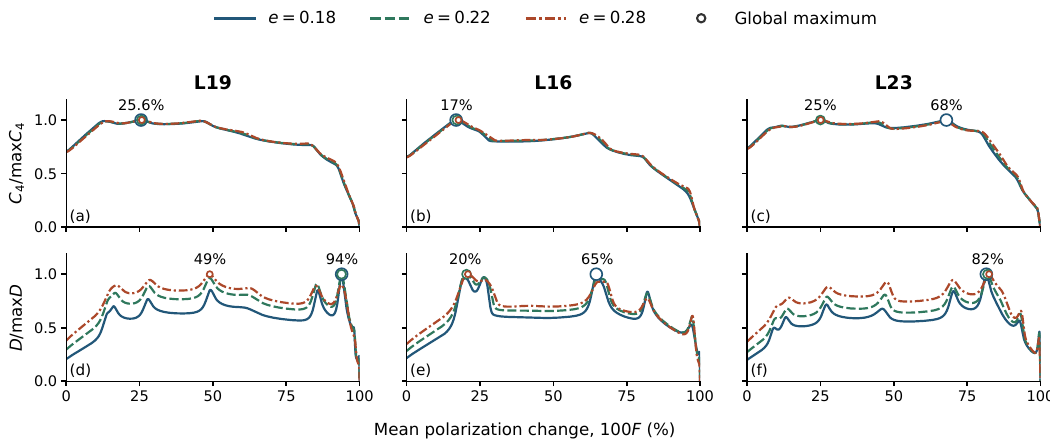}
\caption{Peak selection during reversal at three fields. Columns give the same three seed layouts in both rows. The horizontal axis is the change in mean polarization as a percentage of its final change. (a--c) Fourth spectral moment $C_4$. (d--f) Mean loss rate $D$. Each trace is normalized by its own maximum. Circles mark global maxima and can overlap. Percentages indicate their approximate positions. In L23 the two structural peaks differ by less than 0.005\% at the weakest field.}
\label{fig:peakexchange}
\end{figure*}

\textit{Which peak sets the lead?}---We use $F(t)=[\av{p(t)}-\av{p(0)}]/[p_+-\av{p(0)}]$ to compare peaks at equal reversal progress. We selected L19 and L16 for the largest and second-largest field-to-field ranges of $F(t_D)$ on the principal grid, and L23 for the largest range of $F(\tc)$. Across all 24 layouts the median ranges are 0.78 percentage points for $F(t_D)$ and 0.93 for $F(\tc)$. All nine selected trajectories in Fig.~\ref{fig:peakexchange} use $256^2$ points. Event sites were matched to the $e=0.22$ run of each layout by type and periodic position. Temporal order was checked independently.

In L19 the $C_4$ maximum stays at 25.5--25.8\% reversal. All six reconnections and two pocket closures retain their order. The fourth and sixth reconnections precede loss peaks near 49\% and 94\% reversal. The early peak reaches 85.3\% and 96.5\% of the later maximum at $e=0.18$ and 0.22. At 0.28 the early peak is largest and the later reaches 90.1\% of its height. L16 also has a nearly fixed structural peak (16.9--17.7\%). At $e=0.18$, loss peaks at 64.6\% reversal just after an isolated reconnection. At 0.22 and 0.28 the largest loss occurs at 20.4\% and 20.9\%, shortly after a group of three reconnections. All eight sites common to the three runs retain their order. Four additional events at $e=0.28$ form two short-lived saddle--closure pairs. The early burst has already overtaken the later one between 0.18 and 0.22, where the full catalogs match. Uniform rescaling of time along the same polarization trajectory would preserve peak-height ratios and cannot account for either exchange.

L23 exhibits the converse behavior. The dominant loss peak occurs at 81.5--82.5\% reversal, just after the same matched reconnection at all three fields. Two $C_4$ peaks, just before distinct reconnections near 26\% and 69\% progress, compete to set $\tc$. At $e=0.18$ the late structural peak wins by only 0.0046\%. The total wall length is 0.26\% smaller there, but its $C_4$ per unit length is 0.27\% larger than at the early peak. At $e=0.28$ the total wall length at the late peak is 1.85\% smaller and its fourth moment per unit length is only 0.53\% larger. The early peak then wins. The ratio of late to early $C_4$ is 1.000046, 0.992361 and 0.986709 across the three fields. Independent ETDRK4 integration with the same L23 seeds places the global $C_4$ maximum at the late peak ($F=0.679$) for $e=0.1801$ and the early peak ($F=0.249$) for $e=0.1802$. A large displacement of the maximizing time can thus accompany a very small change in the relative heights of existing structural peaks.

\textit{Wall thickness in a finite-resolution image.}---To test what $C_4$ measures beyond wall length, we change the gradient coefficient to $K$ in Eq.~(\ref{eq:flow}), giving $\partial_t p=K\nabla^2p+p-p^3+e$. The two bulk polarizations and their jump $\Delta p$ stay fixed. The planar wall width $w=2\sqrt{2K}/\Delta p$ varies while disk radii and box size are held fixed. For a hyperbolic-tangent profile, the integrals in Eq.~(\ref{eq:wall}) are
\begin{equation}
 I_1=\frac{(\Delta p)^2}{3w},\qquad
 I_2=\frac{4(\Delta p)^2}{15w^3}.
 \label{eq:width}
\end{equation}
Thus two images with equal total wall length and a factor of two in wall width can differ eightfold in $C_4$. The same variation of $K$ changes front speed and curvature response. We compare images at equal progress through reversal to avoid comparing different switching stages at the same time.

\begin{figure*}[t]
\includegraphics[width=0.94\textwidth]{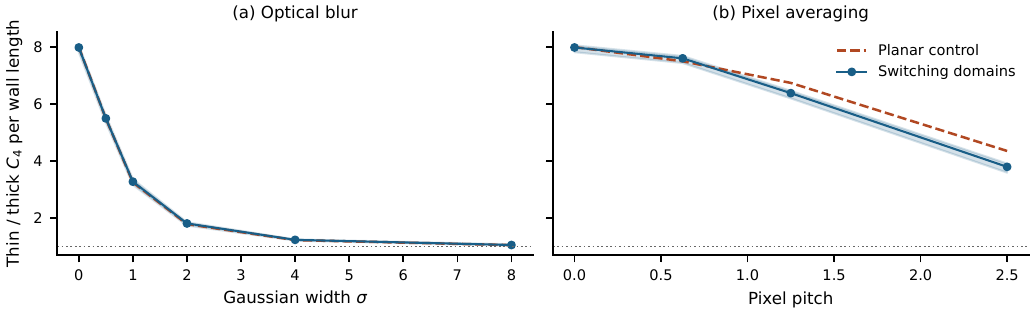}
\caption{Wall-width contrast at fixed switching progress. The ratio compares $C_4/L_w$ for $K=0.5$ and $K=2$ in the same layout at half reversal. Symbols are medians over twelve layouts and shading spans their range. Dashed curves show two well-separated planar walls. (a) Gaussian smoothing with unaltered native sampling. (b) Square-pixel area averages with zero applied optical blur. The horizontal dotted line marks equal signals.}
\label{fig:resolution}
\end{figure*}

At $e=0.22$ we run the first twelve paired layouts at $K=0.5,1,2$, giving $w=1.021,1.444,2.042$. At the halfway point in the change in mean polarization we measure $C_4/L_w$ separately in each image. Without applied blur the median thin-to-thick ratio is 7.99, with a range of 7.82--8.06. A planar control with equal wall length gives 8.00. When Gaussian blur of standard deviation $\sigma$ is applied to the same fields, the contrast decreases [Fig.~\ref{fig:resolution}]. For $\sigma=1,2,4,8$ the respective medians are 3.28, 1.81, 1.24, and 1.05. Each length is extracted from the same blurred image as its fourth moment. The $k^4$ weighting explains this rapid loss of contrast because convolution multiplies the modal power by $\exp(-\sigma^2 k^2)$. Pixel integration alone at pitch 1.25 leaves a ratio of 6.38, whereas the combination of this pitch and $\sigma=2$ gives 1.79. Equivalently, the apparent width inferred from an image is
\begin{equation}
 w_{\rm img}=\left[\frac{4(\Delta p)^2 L_w}{15 A C_4}\right]^{1/3}.
\end{equation}
For native images at half reversal, $w_{\rm img}$ differs from the nominal planar width by at most 1.03\% across the 36 cases. At $\sigma=4$ the three median apparent widths are 4.81, 4.93 and 5.15, even though the physical widths range from 1.02 to 2.04. For an isolated flat wall with $w\ll\sigma$, the smoothed step has first derivative $\Delta p$ times a normalized Gaussian. Its second-derivative norm is $I_{2,\rm obs}\simeq(\Delta p)^2/(4\sqrt{\pi}\,\sigma^3)$, independent of the intrinsic width at leading order. Optical blur and pixel pitch are distinct experimental parameters. These noiseless contrasts quantify attenuation. An experimental detection limit also requires a noise model.

\textit{What can an image tell us?}---The total length of the midpoint contour precedes the global dissipation maximum in all trajectories. The median absolute difference between its peak time and $\tc$ is $0.4$, $0.4$, and $0.2$ at the three fields, compared with an output interval of $0.2$. This agreement makes a geometric interpretation more economical than attributing the timing to transfer of power toward finer scales. With nearly fixed wall width, $C_4$ can track that geometry without assigning a contour level. In L19 this marker precedes both competing loss peaks. A forecast of the largest burst would also have to anticipate their relative heights. The width sweep shows that equally long thin and thick interfaces give different spectral moments. Whether this extra width information improves a prospective timing prediction remains open. Direct contour length provides a demanding baseline for any claim of extra predictive information, especially because a fourth spectral weight amplifies short-wavelength measurement noise.

For time-resolved polarization imaging, the order of competing peaks is itself resolution dependent. In L23 at $e=0.22$, Gaussian smoothing with $\sigma=2$ applied to every frame moves the measured $C_4$ maximum from 25.0\% to 66.4\% reversal. The native $D$ peaks at 81.9\% in both comparisons. Even in the clean L19 image at $e=0.28$, a second $C_4$ peak at 45.5\% reversal reaches 99.4\% of the global maximum. Reporting both peak heights, the spatial resolution and the sampling interval would make this ambiguity visible in a switching experiment.

A prospective test on a ferroelectric capacitor could compare $C_4$ and contour length on the same sequence of polarization images, trigger an alarm using past frames only, and score it against an independently defined loss event on held-out reversals. A terminal switching current measures $\av u$, while the model loss is $\av{u^2}$. Conducting walls can also produce resistive hot spots~\cite{Lynch2026}. Repeated-cycle fatigue in ferroelectric memory and dielectric breakdown in high-field capacitors require distinct endpoints and additional physics, such as defect evolution or an explicit breakdown criterion~\cite{Cai2019}. The present evidence concerns relaxation loss within a single seeded reversal.

\bibliography{references}

\appendix
\section{Numerical protocol}
For the baseline runs, the periodic box has side 80 and $K=1$. Disk radii are $7,8,7.5,6.5$ in every realization. Four centers are sampled uniformly on the torus, rejecting configurations with any edge-to-edge spacing below 5. The reference centers, in radius order, are $(17,18),(55,17),(27,54),(62,59)$. Reference data are separate from the 24 random layouts. For the stable bulk roots $p_-<p_+$ of $p-p^3+e=0$, let $w=2\sqrt{2}/(p_+-p_-)$. With periodic distance $r_i$ to center $i$, the initialization is
\begin{equation}
 p=p_+-(p_+-p_-)\prod_i\frac{1+\tanh[(r_i-R_i)/w]}{2}.
\end{equation}
All four domains are present initially.

A real Fourier transform integrates diffusion exactly within a second-order Strang split. Each local reaction half-step uses explicit midpoint. The principal runs use $128^2$ grid points, step $0.1$, diagnostic interval $0.2$, and final time 110. Each $D$ is evaluated from the instantaneous right-hand side. Contour lengths use interpolated isolines at $(p_-+p_+)/2$ with one replicated row and column for periodic cells. All reported global maxima in the ensemble are interior. The integrated energy-balance residual relative to $\int D\,\mathrm dt$ is below $10^{-4}$. Four layouts at $e=0.22$ and the exceptional layout at $e=0.28$ were repeated at $256^2$ with step $0.05$ and output interval $0.1$. In these five comparisons the global lead changes by at most $1.1$ time units and retains its sign. The reference in Fig.~\ref{fig:reference} uses $256^2$, step $0.025$, and output interval $0.05$. Peak times use the stored samples.
\section{Topology, contour velocity, and spatial partition}
We define each topology change by the simultaneous zeros of $(p-m,\partial_y p,\partial_xp)$, where $m=(p_-+p_+)/2$. Centered differences estimate the event-detection gradients. On time slabs of 0.4 for the principal ensemble and 0.2 for refined runs we bracket all three signs on the eight corners of a periodic space-time cell. We solve for their trilinear-interpolation zero, retain roots inside the cell, merge duplicate roots and classify the eigenvalues of the symmetrized spatial Hessian. A translated two-dimensional cosine test recovers the prescribed saddle, minimum and maximum with time errors below $3\times10^{-4}$ and positional errors below $10^{-4}$ in the test coordinates. Overlapping saddle and closure disks are counted once and assigned to the nearer active center. Event masks use past and future frames.

For speed estimation we use spectral spatial derivatives and the instantaneous right-hand side of the equation, bilinearly interpolated to contour segment midpoints. A regular segment satisfies $|\nabla p|\geq0.25\,\Delta p/(2w)$. On two well-separated planar fronts at $e=0.22$, the measured mean speed is 0.49295 at $128^2$ and 0.49318 at $256^2$, compared with the analytic 0.49338. The regular-wall estimate recovers 99.90\% and 99.94\% of the total dissipation, respectively. To follow connected contours in the two detailed runs, we join periodic contour fragments and match adjacent frames by length-weighted spatial overlap. A new track starts at a merger or split. This assignment affects individual curves in Fig.~\ref{fig:mechanism}(c). The ensemble rms estimates use instantaneous arc-length sums.

For event radius $2w$, $3w$, and $5w$ at a fixed half-window of 2, the median peak-loss fraction in the disks at $e=0.22$ is 14.9\%, 24.3\%, and 37.3\%, respectively. At fixed radius $3w$, half-windows of 1, 2, and 4 give 22.3\%, 24.3\%, and 25.6\%. The outside rms speed increases for all 72 principal cases for each of these five masks. Repeating five trajectories on the refined grid changes the nominal event share by at most 4.7 percentage points at their sampled dissipation maxima. Changes in the partition reflect disk motion, event creation or loss, and evolution of the dissipation field.

For Fig.~\ref{fig:peakexchange}, all runs use step 0.05 and diagnostic interval 0.1. We minimize the sum of periodic distances separately within each event type using one-to-one assignment to $e=0.22$, accepting pairs within four length units. Unmatched sites are retained. Reducing the event-search slab from 0.2 to 0.05 returns the same counts and order in all nine runs. In L23 the two structural peaks precede reference sites 3 and 4 and the dominant loss peak follows site 5 (indices denote time order at $e=0.22$). The three full catalogs contain 6, 8 and 12 events. At $e=0.18$ the small late $C_4$ excess persists at $512^2$ with step 0.025 and output 0.05 (0.0034\%) and at $256^2$ with step 0.0125 and output 0.025 (0.0031\%). These are sampled peak heights in noiseless fields. For L23, fourth-order exponential time-differencing Runge--Kutta (ETDRK4) integration~\cite{KassamTrefethen2005} on a $256^2$ grid ($\Delta t=0.025$, output every step) gave sampled late-to-early $C_4$ peak-height ratios of 1.00003046, 1.00000377, and 0.99998077 at $e=0.18$, $0.1801$, and $0.1802$, respectively.

\section{Width and observation controls}
The width sweep uses $256^2$ collocation points, step 0.1 and output interval 0.4. At $K\ne 1$ the diffusion propagator is $\exp(-K k^2\delta t)$ and the gradient energy is $K\av{|\nabla p|^2}/2$. Each seeded initial wall uses the width appropriate to its $K$. For each layout the progress variable is $[\av p(t)-\av p(0)]/[p_+-\av p(0)]$. We interpolate $C_4$ and contour length separately to the requested progress before taking their ratio. The thinnest and thickest cases at half reversal are compared with the same initial centers. One layout was repeated for all three $K$ at $512^2$, step 0.05 and output interval 0.2. Its unsmoothed $C_4/L_w$ at half reversal changes by less than 0.4\% per case.

Observation lengths use the simulation coordinate units. Gaussian blur is applied to the Fourier amplitudes before any pixel averaging. We form nonoverlapping square block means and recompute derivatives on the resulting grid. The physical $D$ always comes from the native simulation. For the planar control two walls are separated by 40 and sampled on 4096 points normal to the walls. Pixel phase is fixed across the paired runs. All half-reversal images retain a contour. The strongest blur obscures the initial nuclei.

\end{document}